# Epileptic Seizure Classification Using Geometrical Heart Rate Variability Features and Machine Learning

Seyedali Tabatabai Moghadam[1], Mohammad Karimi Moridani[2, *], Melika Khosroshahi[1], Neda Mahmoudi[1]

[1] Department of Biomedical Engineering, Islamic Azad University, North Tehran Branch, Tehran, Iran
[2] Department of Biomedical Engineering, Tehran Medical Sciences, Islamic Azad University, Tehran, Iran

**Corresponding Author:** Dr. Mohammad Karimi Moridani
**ORCID ID:** 0000-0003-0793-3797
**Email:** mkarimi.bme@gmail.com

## Abstract

Epileptic seizures can affect the autonomic nervous system and produce changes in heart rate and rhythm that can be investigated through electrocardiographic (ECG) signals. Heart rate variability (HRV), derived from ECG recordings, therefore provides a potential source of physiological information for seizure-related analysis. In this study, we investigated geometrical characteristics of HRV for distinguishing between seizure and seizure-free states, extending our previous work on geometrical HRV analysis.

A Three Sides Mapping (TSM) approach was used to characterize the geometrical distribution of RR intervals through features including side lengths, angles, and height. Quadratic Mapping (QM) was also investigated as an additional representation of HRV dynamics. The extracted geometrical features were subsequently evaluated using a multilayer perceptron (MLP) classifier. The TSM-derived features showed greater separation between seizure and seizure-free states than the QM coefficients. The highest reported classification performance was a accuracy of 98.53±2.01%, specificity of 99.24±2.18%, sensitivity of 95.90±2.76%, and F1-score of 97.79±1.95%. These findings indicate that geometrical analysis of ECG-derived HRV, particularly using TSM, has potential for distinguishing seizure from seizure-free segments. Further evaluation using larger datasets and subject-independent validation is required to determine its generalizability and potential for prospective seizure prediction.

## 1. Introduction

Epilepsy is a prevalent disorder of the brain affecting people of all ages. Different incidents, such as head injuries, prenatal injuries, and poisoning, can cause epilepsy [1-2]. It may also result from brain damage developed from heart attacks, brain tumors, strokes, Alzheimer’s disease, and alcoholism. Many factors may trigger these recurrent seizures, such as sleep deprivation, stress, alcohol consumption, etc. [3]. The cause of these brief episodes of involuntary movement is the unrestrained electrical discharge in a group of brain cells. Characteristics of each seizure vary and are determined by where the symptoms first appear. Some epileptic seizures, especially in milder forms of epilepsy, may resolve spontaneously without any medical intervention. However, several types of epileptic seizures do not self-recover and can lead to prolonged or life-threatening conditions. Moreover, recurrent seizures can cause significant complications and impact the overall quality of life for individuals with epilepsy. Most seizures do not cause long-term damage to the brain. Still, they are associated with a small risk of death followed by cardiac and respiratory complications and sudden unexpected death in epilepsy (SUDEP) [4]. SUDEP is the sudden unexpected death of a person with epilepsy without reasonable logic [5].

Treatment can help most people with epilepsy reduce or eliminate their seizures. There are a variety of treatments available such as anti-epileptic drugs (AEDs), which are currently the first option in adults, with approximately 70 percent of people's seizures being controlled. They work by changing the chemicals in the brain, which can't cure but can impede these seizures and are sometimes accompanied by common side effects. Subsequently, another option is removing the minor part of the brain causing the damage. This brain surgery becomes an alternative when the AEDs are not responsive and results have shown that the patient isn't at risk for any damage; however, surgery may carry a series of risks that must be discussed with the surgeon beforehand. In certain circumstances, brain surgery is not the answer. That's when we can consider other procedures, such as vagus nerve stimulation (VNS) and deep brain stimulation (DBS). There is also the dietary option called the ketogenic diet, which consists of high fat and low carbohydrates and protein restriction, the initial treatment for epilepsy before the upcoming AEDs. However, this option isn't suggested for adults considering it linking to serious health conditions such as diabetes and cardiovascular disease [6].

Past research has observed that the nervous system functions (both voluntary and involuntary) are affected during these recurrent seizures. More importantly, these seizures are accompanied by drastic changes in the autonomic nervous system (ANS) where heart rate and rhythm are frequently affected [7]. Therefore, the ECG signals have been used for seizure detection and prediction based on the signals associated with established seizures. In 2009, Malarvili et al. conducted a study that reported a sensitivity of 85.7% and a specificity of 84.6% for a particular technique [8]. In various prediction studies based on ECG signals, the predictions rely on classical indices of the HRV (Heart Rate Variability) analyses, extracted either in the time or frequency domain. These indices reflect the regulation of the sympathetic and parasympathetic branches of the autonomic nervous system (ANS) on heart rate [9].

The ANS, also known as the autonomic nervous system or the visceral nervous system, significantly influences the heart's activity without intentional control. It plays a crucial role in emotional experiences and expressions. During moments of excitement, the body exhibits specific reactions, such as an increase in blood pressure and heart rate, accompanied by sensations like "butterflies" and dry mouth, all of which are controlled by the ANS [10]. In some cases, autonomic changes may even lead to sudden death in epileptic patients [11].

In the past few years, plenty of researchers have studied the prediction of epileptic seizures with the help of electroencephalography (EEG) signals. The gold standard for recording epileptic seizures in the hospital was based on these signals gained from video-electroencephalography [12]. Other studies show that research regarding epileptic seizure prediction and detection with the help of electroencephalogram recordings has been increasing. This, incurs patients to have lower potential risks when taking action before the prevalence of the seizure [13]. This type of EEG recording requires wet electrodes on the scalp, which is uncomfortable for the patient and needs a trained nurse to position them.

Furthermore, the detection is based on manual human assessment. As a result, a trained EEG analyst is needed to analyze the EEG, which is time-consuming. Therefore, EEG is unsuitable for an automated wearable long-term seizure detection system at home. It measures voltage fluctuations resulting from ionic current flows within the brain. The time series of such voltage fluctuations (signals) recorded by the EEG is believed to correspond to neural activity. By comparing and contrasting EEG records from multiple patients, the EEG can assist in discovering and characterizing abnormal activity in the brain [14]. Some studies have shown an accuracy of 100% for seizure detection. As for prediction, one of the most effective techniques achieved a sensitivity of 97.5% and a false positive rate of 0.27 per hour [15].

The EEG is a useful tool for localizing the seizure onset zone, but in our study, we aimed to investigate the potential of ECG as an alternative approach for seizure prediction. While EEG has its advantages, such as high temporal resolution and the ability to detect subtle changes in brain activity, it also has some limitations, including the need for specialized equipment, the invasiveness of some EEG recording methods, and the potential for artifacts and noise that can affect the accuracy of the results. On the other hand, ECG is a non-invasive, widely available, and relatively inexpensive tool that can provide valuable information about the autonomic nervous system, which has been shown to be involved in the pathophysiology of seizures. Additionally, ECG can be recorded simultaneously with other physiological signals, such as EEG or electromyography (EMG), to provide a more comprehensive picture of brain function and seizure activity. Therefore, we believe that ECG has great potential as a complementary tool for seizure prediction, and we are excited to explore its usefulness in future research further.

Combining electrocardiography with electroencephalography for the detection of epileptic seizures offers several potential benefits. Particularly for patients with focal epilepsy, ECG can complement EEG-based seizure detection algorithms, providing added value [16]. The integration of ECG with behind-the-ear EEG has shown promise in enhancing the sensitivity of seizure detection, enabling more dependable seizure documentation outside hospital settings [17].

Notably, ECG features alone have demonstrated encouraging results in automatically detecting all seizure types, achieving clinically meaningful performance [18]. ECG-based algorithms exhibit robustness and effectiveness in detecting epileptic seizure events, even in the presence of noise and artifacts in EEG data [19]. By incorporating ECG into seizure detection systems, the accuracy and reliability of identifying epileptic seizures can be significantly improved, leading to enhanced monitoring, diagnosis, and analysis of epilepsy [20].

This study investigates the potential of geometrical features extracted from ECG-derived HRV for distinguishing between seizure and seizure-free states. However, we are unable to diagnose solely based on these signals. A variety of factors could cause heart rate oscillations. As a result, we must determine what causes them. To do so, we extract the signal and the QRS waves from patients’ ECG recordings, change their phase space to use more discriminant features, and differentiate the two states of a healthy recording with one prone to these seizures. We will use more discriminant features such as angles between vectors, height and sides of triangles, slopes of polynomial phase spaces, and the help of standard deviation and means calculated.

The following paper is constructed as follows: Section 2 is the materials and methods, which include the data acquisition in our paper collected from PhysioNet; section 3 is the results, and section 4 is our study's discussion and conclusion.

# 2 Materials and Methods

## 2.1 Database

ECG recordings were obtained from the PhysioNet Post-Ictal Heart Rate Oscillations in Partial Epilepsy database [21]. According to the original cohort description, the recordings were obtained from five female patients with partial epilepsy, aged 31–48 years, with no clinical evidence of heart disease. Single-lead ECG signals were recorded at a sampling frequency of 200 Hz according to the original database acquisition protocol. ECG and EEG signals were acquired simultaneously, with the EEG recordings providing the reference for determining seizure onset and offset. The original recordings were collected under a protocol approved by the Committee on Clinical Investigations of Beth Israel Deaconess Medical Center.

The available data comprise multiple ECG recordings, and more than one recording may originate from the same subject. Therefore, individual ECG records were not considered independent patients when describing the study population. In the present study, the analysis was performed on the available ECG records and their annotated seizure events rather than treating each record as a separate subject. Figure 1 summarizes the analyzed ECG records and the corresponding annotated seizure events.

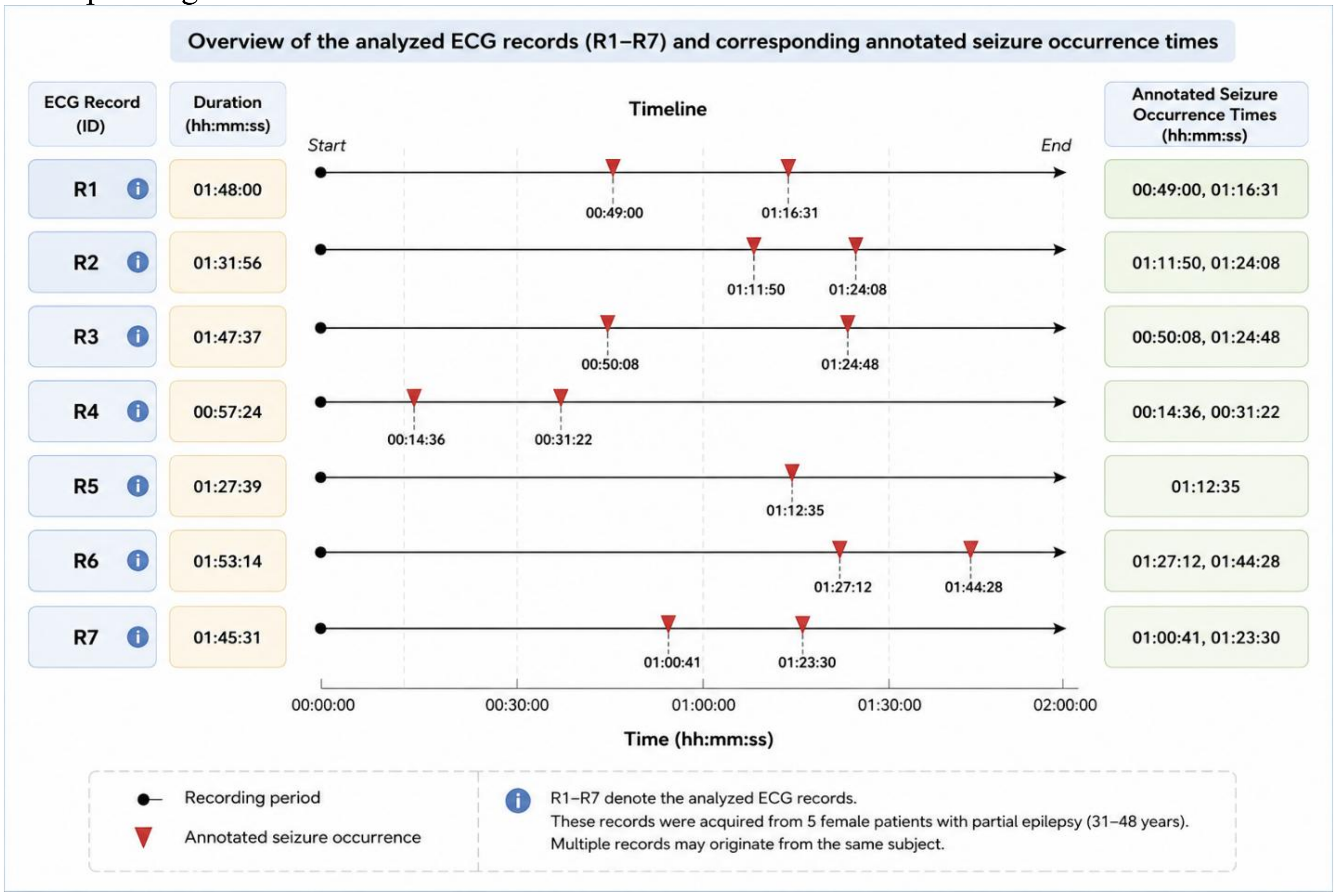

**Figure 1.** Overview of the seven analyzed ECG records (R1–R7) and the corresponding annotated seizure occurrence times. Multiple records may originate from the same subject.

## 2.2 Segment Definition and ECG Preprocessing

For each annotated seizure event, two ECG periods were considered for analysis. The seizure (S) period corresponded to the annotated interval between seizure onset and seizure offset. The seizure-free (SF) period was defined as the ECG interval between 10 and 5 min before the annotated seizure onset. These two states were subsequently used for geometrical feature extraction and classification.

The ECG signals were preprocessed before RR-interval extraction. A fourth-order Butterworth band-pass filter with cutoff frequencies of 0.5 and 40 Hz was applied to reduce low-frequency baseline fluctuations and high-frequency noise. The mean value of each processed ECG segment was subsequently removed to eliminate its DC offset. QRS complexes were detected using the Pan–Tompkins algorithm, and consecutive R-peak locations were used to calculate RR intervals. The resulting RR-interval sequences constituted the HRV time series used as the input to the subsequent geometrical analyses.

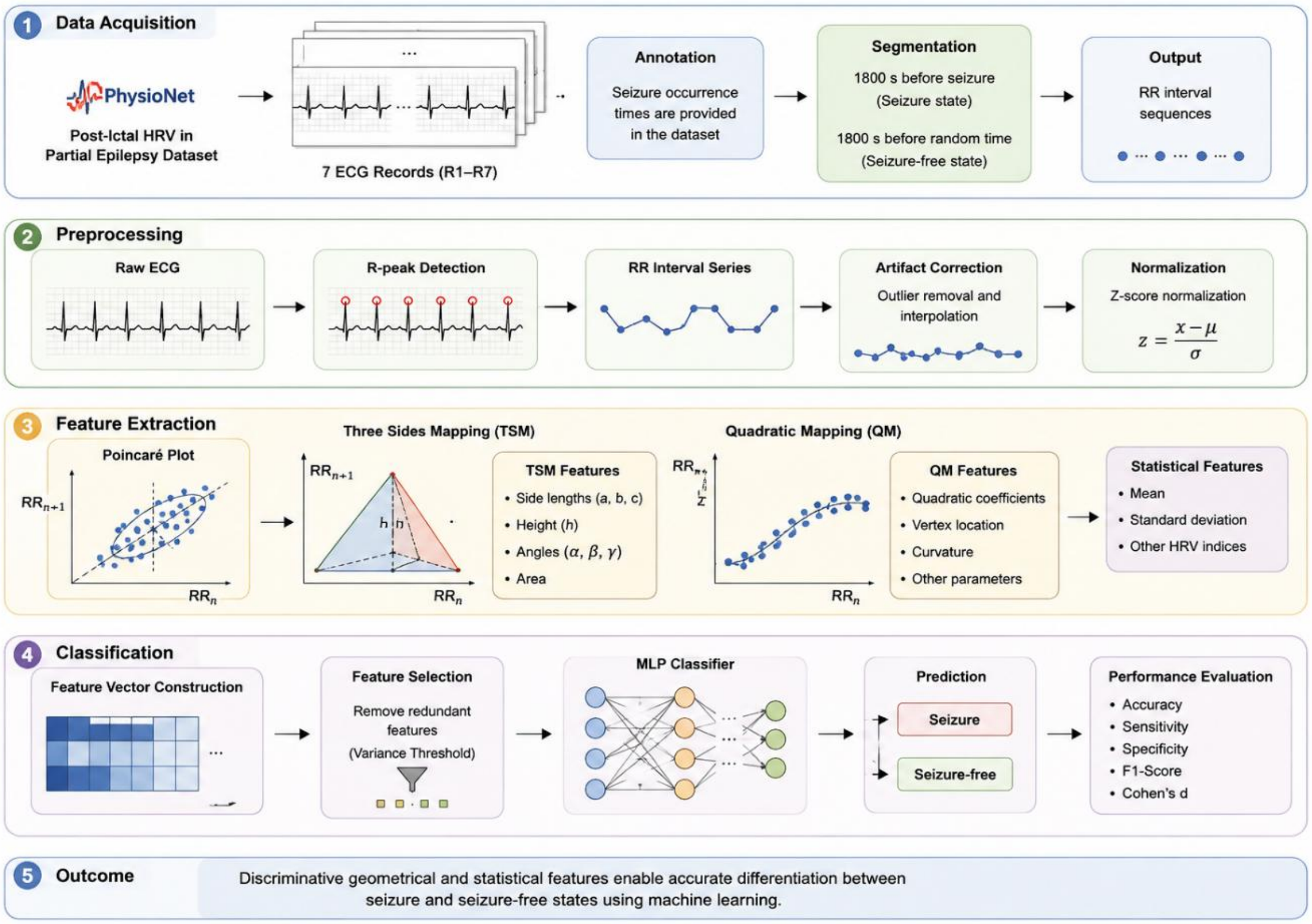

**Figure 2.** Overall workflow of the proposed method, including ECG preprocessing, RR-interval extraction, geometrical feature extraction using Poincaré plot, Three Sides Mapping (TSM), and Quadratic Mapping (QM), followed by MLP-based classification of seizure and seizure-free states.

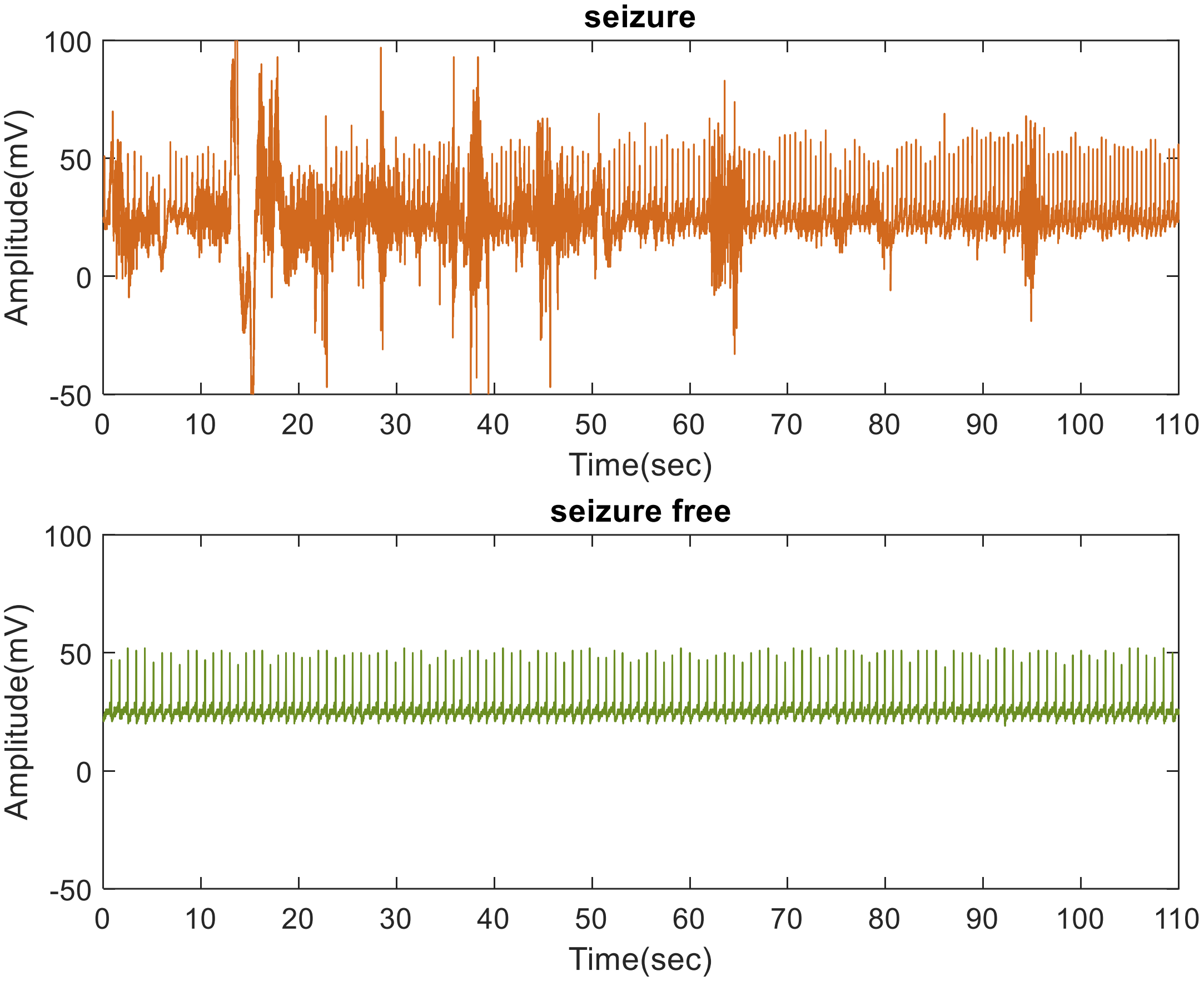

**Figure 3.** ECG signal in two seizure and seizure-free periods

Figure 3 illustrates representative ECG segments from the two states considered in this study. The seizure (S) segment corresponds to the annotated interval between seizure onset and seizure offset, whereas the seizure-free (SF) segment was selected from the interval between 10 and 5 min before the annotated seizure onset. These two states were subsequently compared to investigate differences in ECG-derived cardiac dynamics.

## 2.3 Poincaré Plot Representation

Following ECG preprocessing and R-peak detection, consecutive RR intervals were extracted for HRV analysis. The Poincaré plot, also referred to as a return map, provides a nonlinear geometrical representation of RR-interval dynamics in a two-dimensional Cartesian plane [25]. Each point in the plot is defined by two consecutive RR intervals, $RR_n$ and $RR_{n+1}$, representing the current and subsequent intervals, respectively.

The distribution of points in the Poincaré plot is commonly characterized by two standard descriptors, SD1 and SD2. SD1 represents the dispersion of points perpendicular to the line of identity and reflects short-term beat-to-beat variability, whereas SD2 represents the dispersion along the line of identity and reflects longer-term variability. These descriptors are calculated according to Equations (1) and (2).

$$SD_1^2 = \frac{1}{2}\sigma^2(S_n - S_{n+1}) = \frac{1}{2}SDSD^2 \tag{1}$$

$$SD_2^2 = 2SDS_n^2 - \frac{1}{2}SDSD^2 \qquad (2)$$

In this study, the Poincaré representation was used as the conventional phase-space representation of RR-interval dynamics and as a basis for comparison with the proposed geometrical mappings described in the following sections. Figure 4 illustrates representative Poincaré plots obtained from the seizure and seizure-free ECG segments.

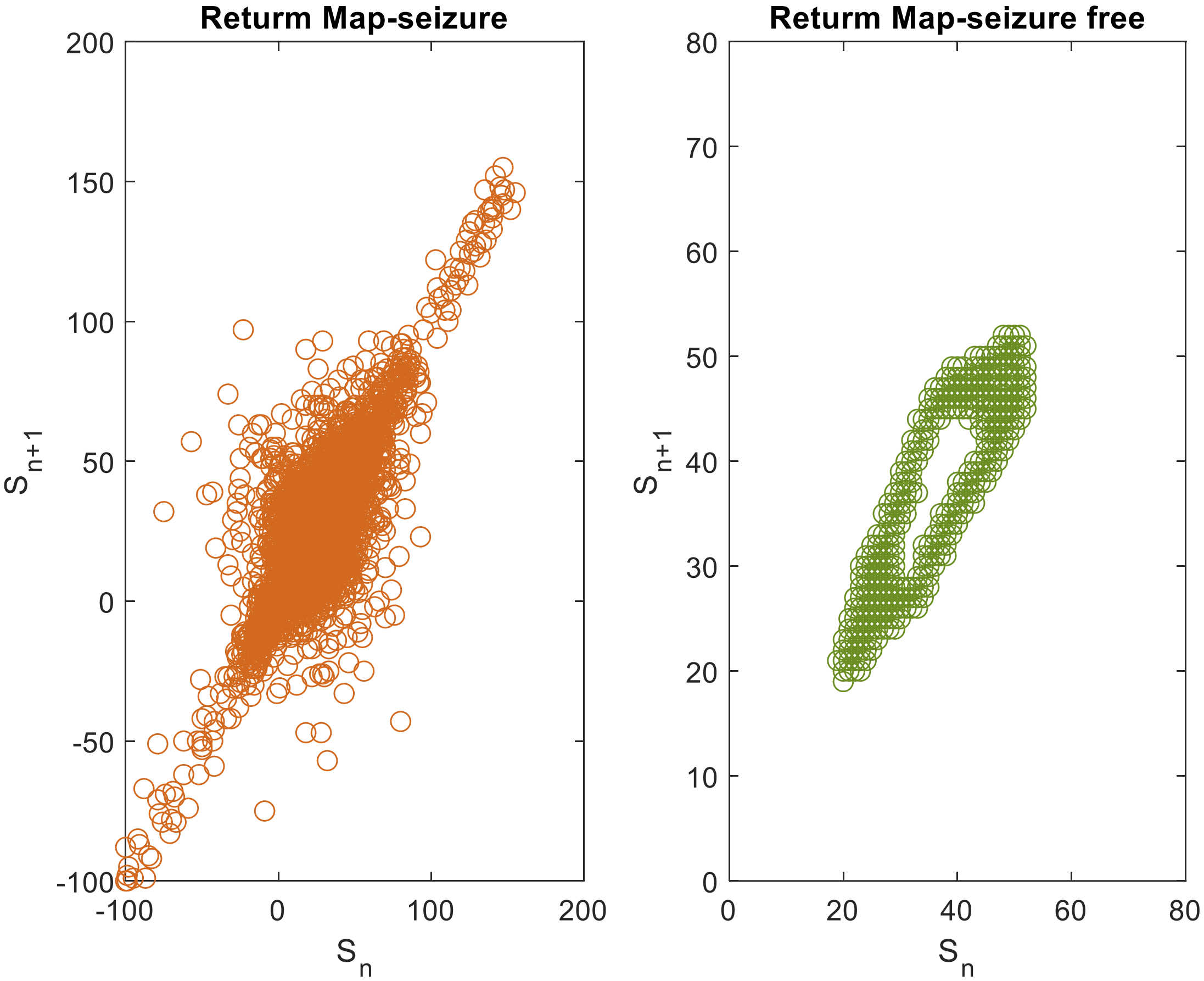

**Figure 4.** Poincare plot with standard descriptors of SD1 and SD2 for seizure and seizure-free periods

## 2.4 Three Sides Mapping (TSM)

Conventional Poincaré analysis characterizes the geometrical distribution of consecutive RR intervals primarily using descriptors such as SD1 and SD2. Although these descriptors provide information about short- and long-term HRV variability, additional characteristics of the point distribution may be represented using alternative geometrical mappings [26-31]. In this study, the Three Sides Mapping (TSM) was used to transform the RR-interval representation into a three-sided geometrical structure from which additional features, including side lengths, height, and angles, were extracted. The purpose of this representation was to quantitatively characterize differences in HRV geometry between the seizure and seizure-free periods.

The Three Sides Mapping (TSM) is a new and different mapping method compared to the Poincaré plot. The Poincaré plot is a linear tool that has been widely used in HRV studies, but it has some limitations in detecting non-linear dynamics of HRV time series. On the other hand, TSM provides more information about HRV dynamics by extracting geometric features from the new map. Therefore, we believe that TSM is a more suitable method for detecting different arrhythmias and distinguishing the behavior of HRV.

### 2.4.1 Construction of the TSM

The TSM construction was based on consecutive RR-interval points and the mean RR interval of each analyzed segment. For each segment, the mean RR interval was first calculated and used as a reference in constructing the new geometrical representation. The transformation used to generate the TSM coordinates is defined in Equation (3).

$$mean(S) = \bar{S} = \frac{1}{n}\sum_{i=1}^{n} S_i \quad (3)$$

It consists of the following pairs:

$$\left(x_i, abc(\bar{S} - y_i)\right)$$

$$(x_i = S_1, S_2, S_3, \ldots) \quad (y_i = S_2, S_3, S_4, \ldots)$$

Using the transformed coordinates, a three-sided geometrical representation was constructed from the distribution of the mapped points. Figure 5 illustrates representative TSM distributions for the seizure and seizure-free states. The geometry of the resulting representation was subsequently quantified using three side lengths ($D_1$, $D_2$, and $D_3$), the corresponding angles, and the height ($H$).

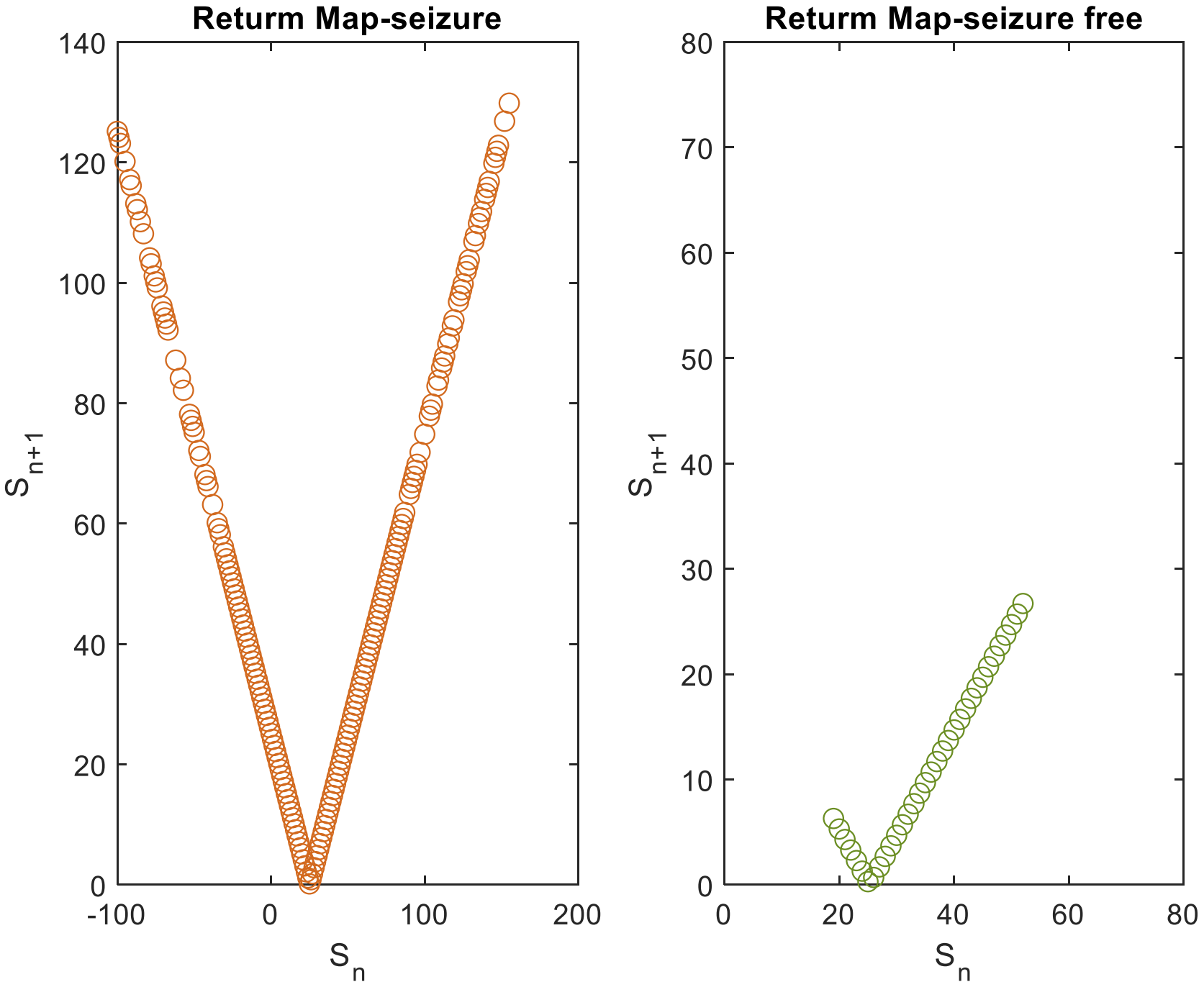

**Figure 5.** State-specific TSM distribution in terms of seizures and seizure-free states

To extract different features, we need to create a new phase space in the shape of three sides based on the distribution of points. After finding the relationship between all vertices of the TSM, we extracted three features: sides (D1, D2 & D3), height (H), and angles ($\hat{A}$,$\hat{B}$ &$\hat{C}$) [32]. Figure 6 shows side features according to TSM for seizures and seizure-free states. The lengths of the three sides were calculated from the coordinates of the corresponding vertices using the distance relationship given in Equation (4) [30].

$$
\begin{aligned}
DS1 &= \sqrt{(x_A - x_B)^2 + (y_A - y_C)^2} \\
DS2 &= \sqrt{(x_B - x_C)^2 + (y_B - y_C)^2} \\
DS3 &= \sqrt{(x_C - x_A)^2 + (y_C - y_A)^2}
\end{aligned}
\tag{4}
$$

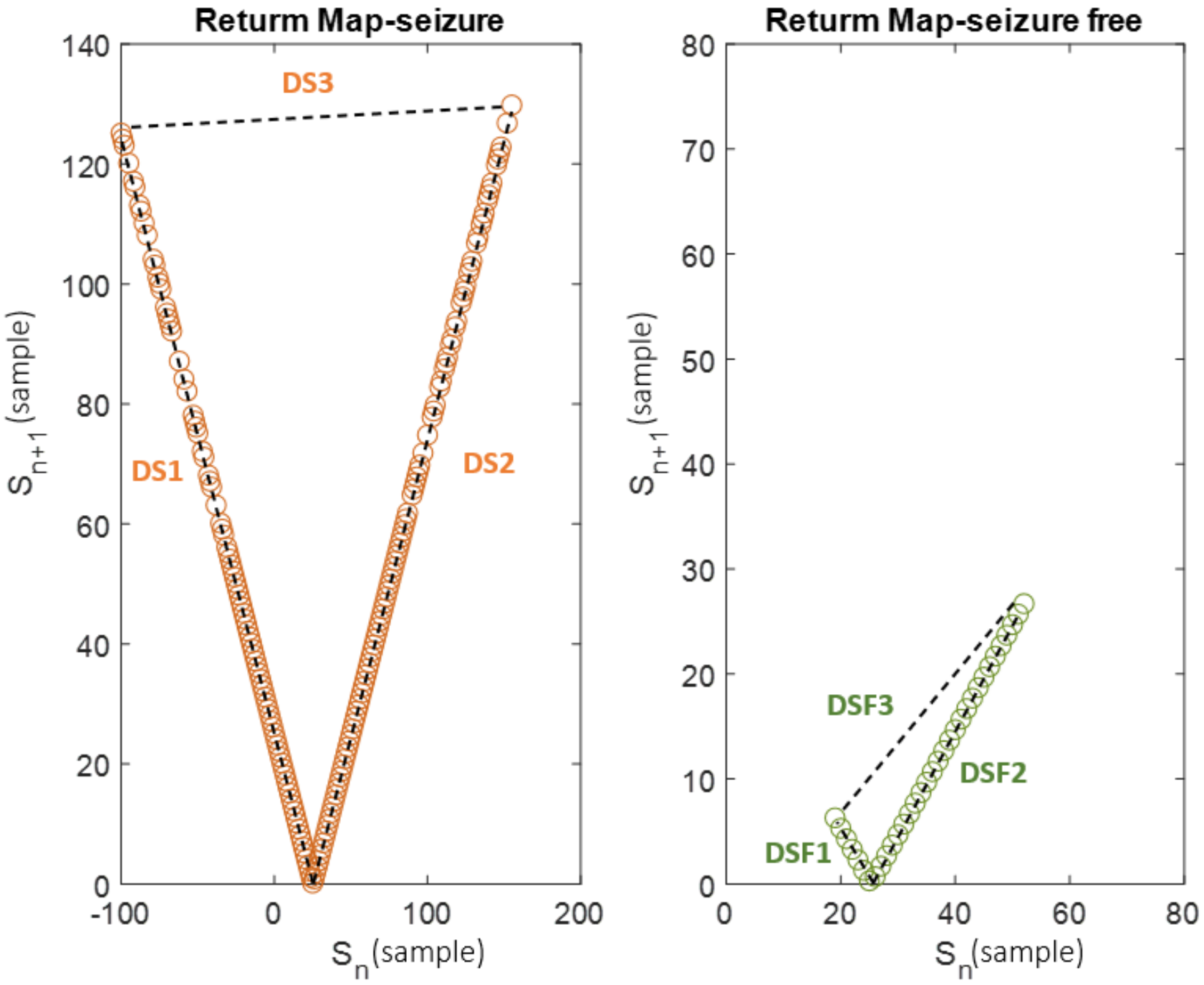

**Figure 6.** Extracted sides feature from TSM

After determining the three side lengths, the corresponding angles of the TSM were calculated using Equation (5). These angular descriptors provide additional information about the geometry of the mapped RR-interval distribution.

$$
\begin{aligned}
\hat{A} &= \cos^{-1}\left(\frac{AB+AC-BC}{2(AB \times AC)}\right) \\
\hat{B} &= \cos^{-1}\left(\frac{AB+BC-AC}{2(AB \times BC)}\right) \\
\hat{C} &= \cos^{-1}\left(\frac{BC+AC-AB}{2(BC \times AC)}\right)
\end{aligned}
\tag{5}
$$

The angles created in TSM for seizures and seizure-free states are shown in Figure 7.

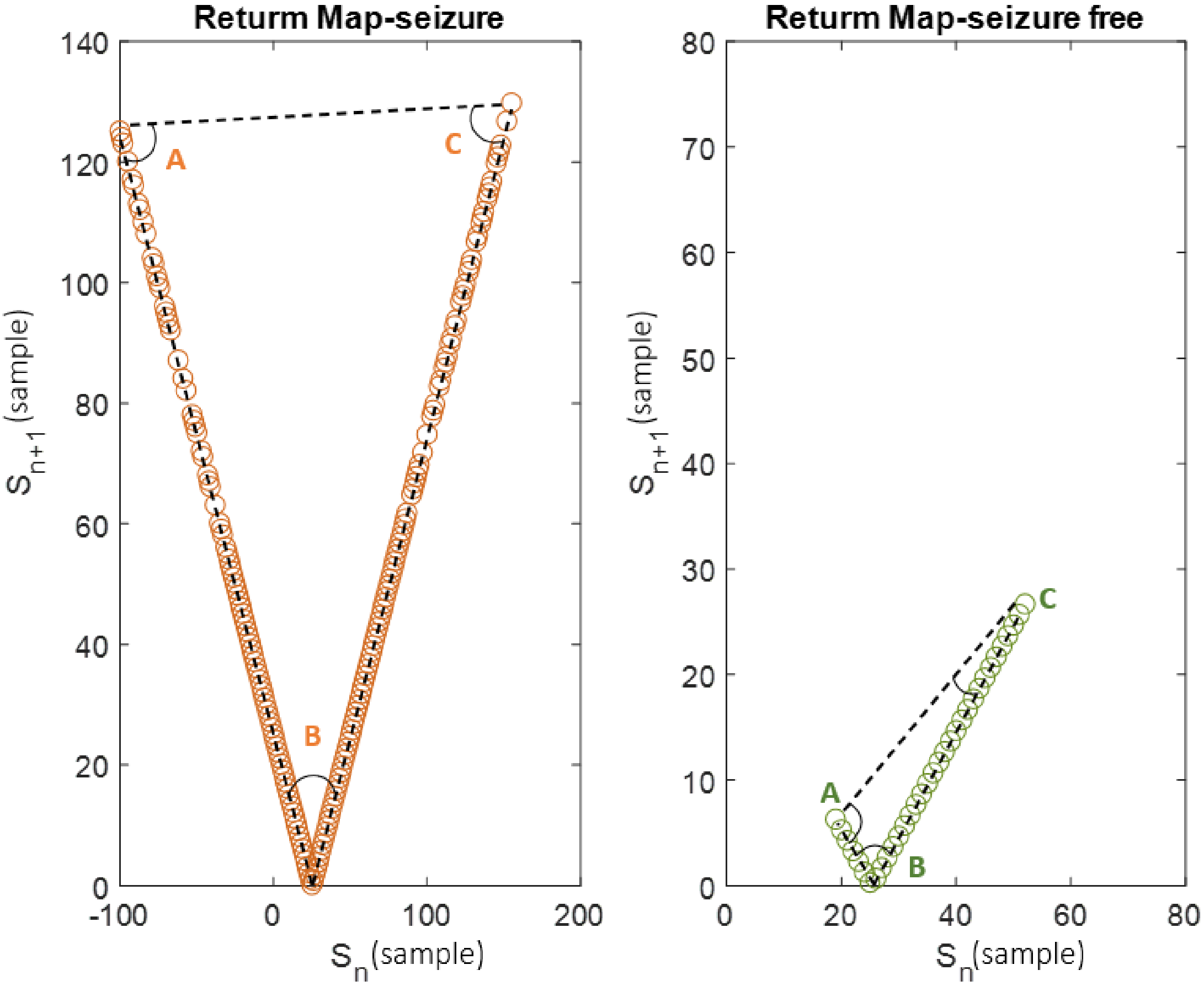

**Figure 7.** The angles created in TSM for states of seizures and seizure-free

Finally, Figure 8 illustrates the height of the studied TSM. The height of the TSM was calculated using Equation (6) and was included as an additional geometrical descriptor of the mapped RR-interval distribution [30].

$$
\begin{gathered}
H_{DS3} = DS2 \sin(\hat{C}) \\
H_{DSF3} = C \sin(\hat{A})
\end{gathered}
\tag{6}
$$

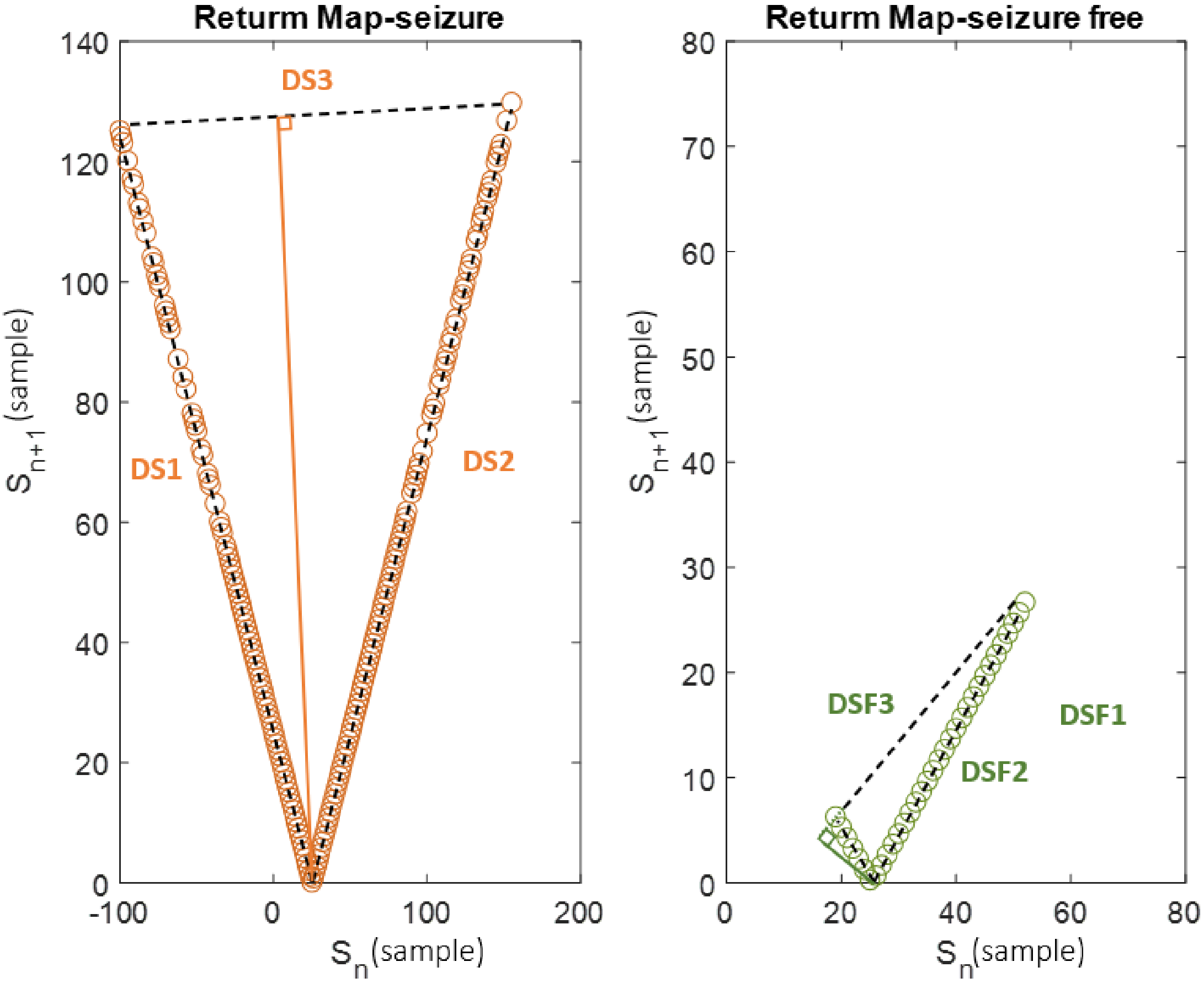

**Figure 8.** Height estimation in TSM

## 2.5 Quadratic Mapping (QM)

In addition to the TSM, Quadratic Mapping (QM) was evaluated as a supplementary representation of RR-interval dynamics [33–35]. Similar to the TSM, the QM was constructed using consecutive RR intervals and the mean RR interval of each analyzed segment. A quadratic model was fitted to the mapped RR-interval distribution, as defined in Equation (7).

$$
\begin{gathered}
(x_i, (\bar{S} - y_i)^2) \\
(x_i = S_1, S_2, S_3, \ldots) \quad (y_i = S_2, S_3, S_4, \ldots)
\end{gathered}
\tag{7}
$$

In Equation (7), $P_1$, $P_2$, and $P_3$ denote the coefficients of the quadratic model. These coefficients characterize the fitted quadratic representation of the RR-interval distribution and were extracted for each analyzed segment. The resulting coefficients were subsequently compared between the seizure and seizure-free states. Figure 9 illustrates representative QM distributions obtained from the seizure and seizure-free RR-interval segments.

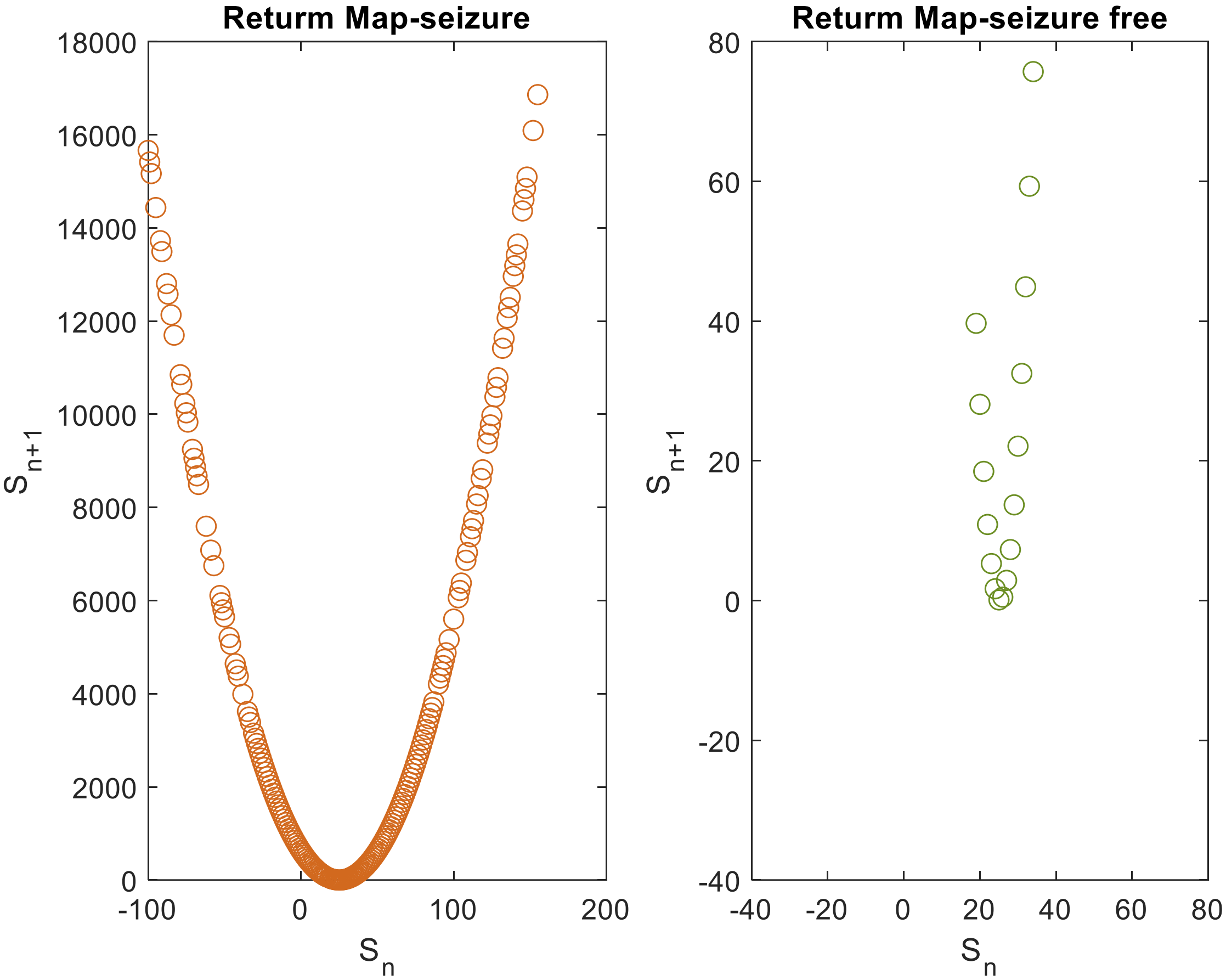

**Figure 9.** Representative Quadratic Mapping distributions for seizure and seizure-free RR-interval segments.

## 2.6 Classification Using Multilayer Perceptron (MLP)

An MLP neural network was used to classify the seizure and seizure-free segments based on the geometrical features extracted from the HRV representations. The input layer consisted of neurons corresponding to the number of features included in each evaluated feature set. The network contained two hidden layers, and the output layer consisted of two neurons corresponding to the seizure and seizure-free classes. The network weights were optimized using the backpropagation algorithm. The number of neurons in the hidden layers was determined empirically by evaluating different network configurations. The configuration providing the highest classification performance consisted of two hidden layers with six neurons in each layer.

MLPs offer flexibility in handling diverse types of input data and output classes, making them suitable for our study. The MLP architecture employed in our study consisted of two hidden layers. This design enabled us to learn complex features and relationships from the ECG signals, facilitating accurate predictions of seizure occurrence. Figure 10 illustrates the structure of the MLP network. Classification performance was evaluated using 5-fold cross-validation at the segment level. The dataset was divided into five folds. In each iteration, four folds (80% of the data) were used to train the MLP classifier, while the remaining fold (20% of the data) was used for testing. This procedure was repeated five times, ensuring that each fold was used once as the test set. Classification performance was reported as mean ± standard deviation across the folds.

The input variables in the MLP network consisted of geometric features extracted from HRV, with the number of neurons in the input layer matching the number of these features. The output layer had two neurons representing the occurrence of an epileptic seizure or non-seizure. To determine the optimal structure of the MLP network with maximum accuracy, the number of neurons in the hidden layer was determined through trial and error [36-37]. In summary, the use of MLP in our study was motivated by its ability to model non-linear relationships in complex ECG signals. Its flexibility and capacity to handle diverse input data made it a suitable choice for seizure prediction.

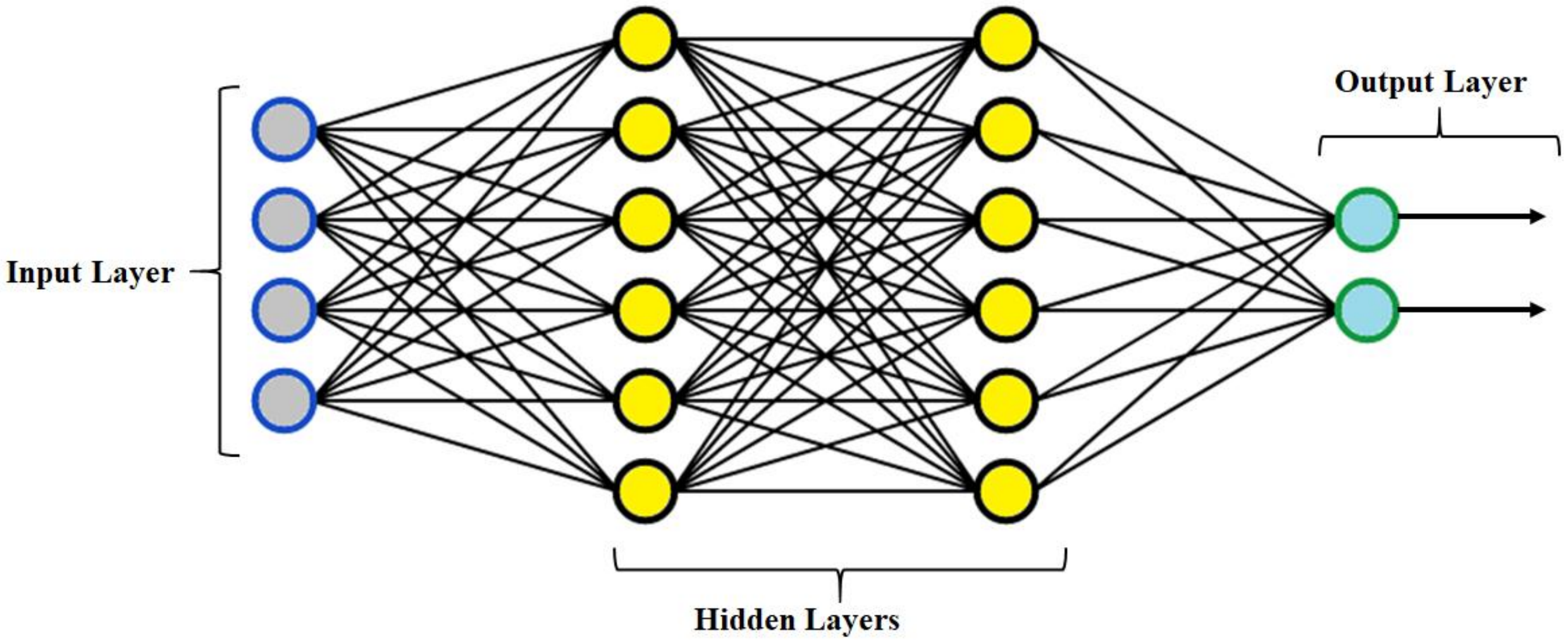

**Figure 10.** Multilayer perceptron neural network (MLPNN) architecture.

## 2.7 Cohen’s d Effect Size

Cohen’s $d$ was used to quantify the standardized difference between the seizure and seizure-free states for each extracted feature [33]. It was calculated as the difference between the mean feature values of the two states divided by their pooled standard deviation, as defined in Equation (8). A larger absolute value of $d$indicates greater separation between the two states, whereas values closer to zero indicate greater similarity.

$$
\begin{aligned}
d &= \frac{M_1 - M_2}{\sqrt{\frac{SD_1^2 + SD_2^2}{2}}} \\
r &= \frac{d}{\sqrt{((D^2)+4)}}
\end{aligned}
\tag{8}
$$

# 3. Results

The available database records used in the present analysis comprised seven annotated ECG recordings containing ten seizure events. HRV-derived geometrical features were evaluated for the seizure and seizure-free segments obtained from these recordings. As defined in the Methods section, the seizure state corresponded to the annotated seizure period, whereas the seizure-free state corresponded to the interval between 10 and 5 min before seizure onset.

Table 1 presents the three side-length features ($D_1$, $D_2$, and $D_3$) extracted from the TSM for the seizure and seizure-free states. Differences in the values of these features can be observed between the two states across the analyzed recordings.

**Table 1.** Side-length features extracted from the TSM for seizure and seizure-free states.

| Record | DS1 | DS2 | DS3 | DSF1 | DSF2 | DSF3 |
|---|---|---|---|---|---|---|
| R1 | 76.36 | 70.38 | 104.09 | 55.15 | 22.53 | 59.66 |
| R2 | 51.70 | 89.09 | 103.54 | 8.04 | 41.01 | 42.23 |
| | 19.17 | 50.91 | 54.99 | 8.04 | 39.59 | 40.84 |
| R3 | 62.22 | 85.88 | 106.28 | 8.48 | 37.76 | 38.79 |
| | 175.39 | 183.59 | 254.06 | 8.48 | 37.74 | 38.78 |
| R4 | 176.77 | 183.84 | 255.04 | 11.08 | 41.01 | 42.70 |
| R5 | 73.24 | 63.63 | 97.22 | 5.48 | 18.38 | 19.35 |
| R6 | 43.32 | 62.22 | 76.24 | 17.83 | 25.45 | 31.53 |
| | 22.29 | 29.70 | 37.40 | 17.67 | 25.45 | 31.57 |
| R7 | 156.71 | 179.62 | 238.56 | 74.79 | 25.45 | 79.06 |
| Mean | 85.72 | 99.89 | 132.74 | 21.51 | 31.44 | 42.45 |
| STD | 61.07 | 59.30 | 83.55 | 23.72 | 8.73 | 16.45 |

Table 2 presents the angular features extracted from the TSM for the seizure and seizure-free states. The results show variations in the TSM angles between the two states across the analyzed recordings.

**Table 2.** Angular features extracted from the TSM for seizure and seizure-free states.

| Record | $\widehat{A}$ (S) | $\widehat{B}$ (S) | $\widehat{C}$ (S) | $\widehat{A}$ (SF) | $\widehat{B}$ (SF) | $\widehat{C}$ (SF) |
|---|---|---|---|---|---|---|
| R1 | 42.54 | 90.26 | 47.18 | 22.18 | 90.24 | 67.57 |
| R2 | 59.35 | 90.69 | 29.95 | 75.82 | 93.21 | 10.96 |
| | 67.71 | 91.89 | 20.39 | 75.45 | 93.20 | 11.34 |
| R3 | 53.90 | 90.25 | 35.83 | 76.72 | 90.64 | 12.63 |
| | 46.27 | 90.06 | 43.65 | 76.69 | 90.66 | 12.63 |
| R4 | 46.12 | 90.00 | 43.87 | 73.77 | 91.18 | 15.04 |
| R5 | 40.88 | 90.23 | 48.87 | 71.69 | 91.86 | 16.43 |
| R6 | 54.69 | 90.68 | 34.62 | 53.78 | 91.78 | 34.43 |
| | 52.56 | 90.85 | 36.58 | 53.64 | 92.35 | 34.00 |
| R7 | 48.84 | 90.09 | 41.06 | 18.78 | 90.11 | 71.10 |
| Mean | 51.28 | 90.50 | 38.20 | 59.85 | 91.52 | 28.61 |
| STD | 8.14 | 0.57 | 8.63 | 22.56 | 1.14 | 23.18 |

Table 3 presents the height ($H$) extracted from the TSM for the seizure and seizure-free states. The height values also differ between the two states across the analyzed recordings.

**Table 3.** Height feature extracted from the TSM for seizure and seizure-free states.

| Record | $S_{HEIGHT}$ | $SF_{HEIGHT}$ |
|---|---|---|
| R1 | 54.11 | 21.27 |
| R2 | 51.88 | 9.32 |
| | 21.26 | 8.47 |
| R3 | 51.02 | 8.62 |
| | 127.95 | 9.05 |
| R4 | 122.98 | 11.56 |
| R5 | 49.68 | 5.64 |
| R6 | 38.92 | 14.13 |
| | 18.81 | 15.18 |
| R7 | 123.90 | 21.07 |
| Mean | 66.05 | 12.43 |
| STD | 42.46 | 5.38 |

Another transition of phase space, QM, was tested. In this approach, the amounts calculated didn't show much difference between the two states, as shown in Table 4.

**Table 4.** Quadratic model coefficients in seizure and seizure-free states.

| Record | $P_1S$ | $P_2S$ | $P_3S$ | $P_1SF$ | $P_2SF$ | $P_3SF$ |
|---|---|---|---|---|---|---|
| R1 | 1 | -52.47 | 688.20 | 1 | -52.13 | 679.40 |
| R2 | 1 | -55.11 | 759.30 | 1 | -55.36 | 766.20 |
| | 1 | -55.11 | 759.20 | 1 | -55.36 | 766.30 |
| P3 | 1 | -50.54 | 638.70 | 1 | -50.6 | 640.20 |
| | 1 | -50.31 | 632.70 | 1 | -50.62 | 640.60 |
| R3 | 1 | -50 | 624.90 | 1 | -49.68 | 617 |
| P5 | 1 | -141.60 | 5011 | 1 | -131.7 | 4339 |
| R4 | 1 | -51.27 | 657 | 1 | -47.41 | 561.80 |
| | 1 | -45.53 | 518.20 | 1 | -46.97 | 551.60 |
| R5 | 1 | -55.65 | 774.30 | 1 | -55.78 | 777.90 |
| Mean | 1 | -60.75 | $1.10×10^3$ | 1 | -59.56 | $1.03×10^3$ |
| STD | 0 | 28.56 | $1.37×10^3$ | 0 | 25.54 | $1.16×10^3$ |

P1, P2, and P3 represent the coefficients of the fitted quadratic model; S: seizure; SF: seizure-free.

Figure 11 shows the distributions of the TSM-derived D1, D2, D3, and height features in the seizure and seizure-free states. Table 5 presents the Cohen’s d effect sizes for the TSM and QM features in the seizure and seizure-free states. The TSM-derived features showed larger effect sizes than the QM coefficients, indicating greater separation between the seizure and seizure-free states for the TSM representation.

**Table 5.** Cohen’s d effect sizes for seizure and seizure-free states.

| Feature | d | r |
| --- | --- | --- |
| Height | 1.77 | 0.66 |
| D1 side | 1.54 | 0.61 |
| D2 side | 1.64 | 0.63 |
| D3 side | 1.57 | 0.61 |
| P1 | NaN | NaN |
| P2 | -0.04 | -0.02 |
| P3 | 0.05 | 0.02 |

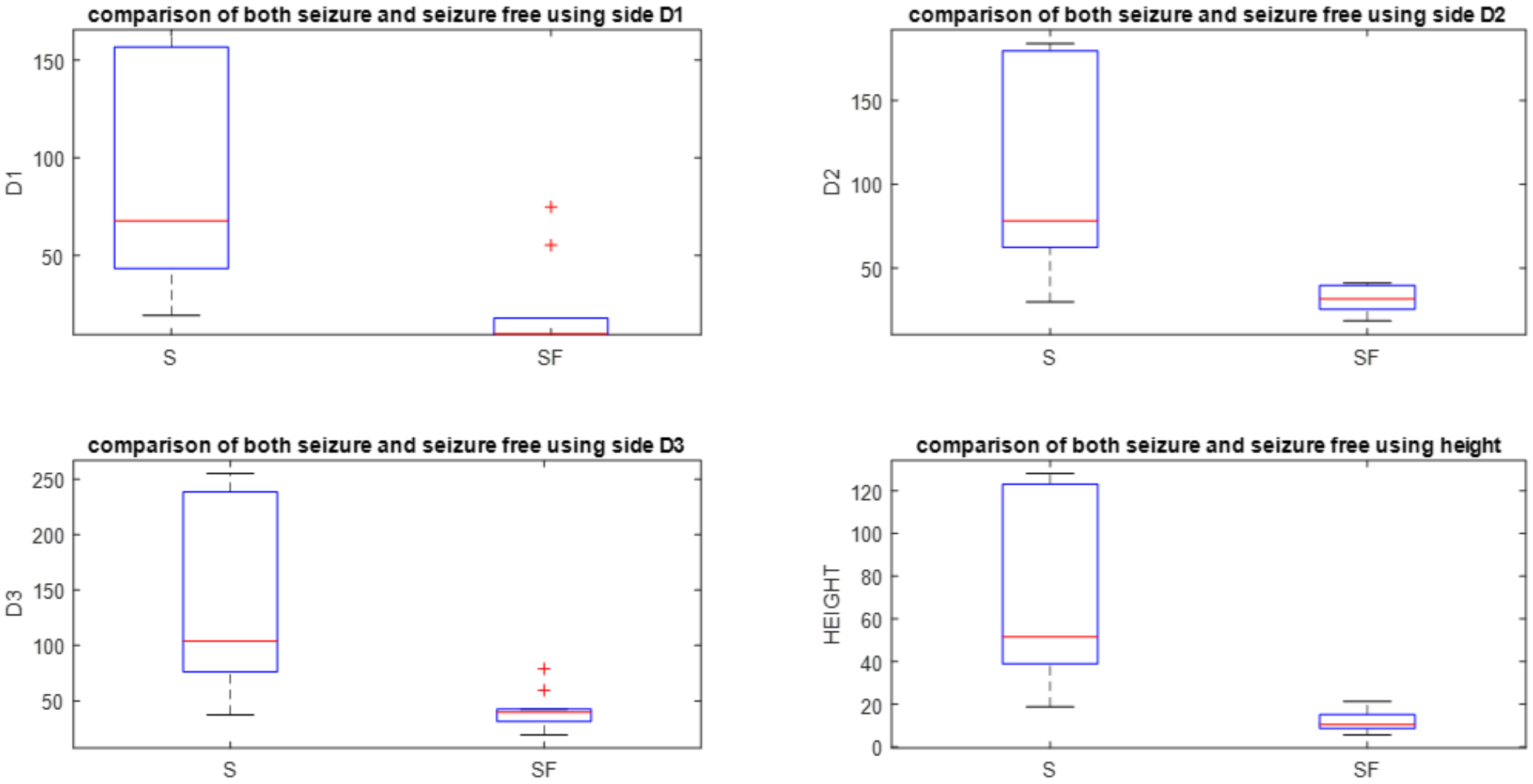

**Figure 11.** Box plots of D1, D2, D3, and height in seizure and seizure-free states.

## 3.1 Classification Performance

Classification performance was evaluated using sensitivity, specificity, accuracy, and F1-score. These metrics were calculated based on the classification of seizure and seizure-free segments. The corresponding definitions are provided in Equation (9) [28].

$$
\begin{gathered}
Sensitivity\ (\%) = \frac{TP}{TP+FN} \times 100 \\
Specificity(\%) = \frac{TN}{TN+FP} \times 100 \\
Accuracy(\%) = \frac{TP+TN}{TP+TN+FP+FN} \times 100 \\
F1-Score(\%) = \frac{2TP}{TP+\frac{1}{2}(FP+FN)} \times 100
\end{gathered}
\tag{9}
$$

TP, TN, FP, and FN were defined as follows:

**TP (true positive):** seizure segments correctly classified as seizure.

**TN (true negative):** seizure-free segments correctly classified as seizure-free.

**FP (false positive):** seizure-free segments incorrectly classified as seizure.

**FN (false negative):** seizure segments incorrectly classified as seizure-free.

The performance evaluation of our proposed algorithm is calculated in Table 6. We initially calculated each feature's sensitivity, accuracy, and specificity, followed by the performance evaluation of each feature separately and then combined. We have conducted experiments with different combinations of layers and neurons and found that the best-performing structure had two hidden layers with six neurons in each layer.

In Table 6, the last row represents the best experimental results. The superior performance of this method can be attributed to several factors. Firstly, the machine learning model utilized in this approach can capture comprehensive information from each ECG signal. This model has been trained extensively to learn and extract relevant features, enabling it to represent the dynamic characteristics of the ECG signals effectively. By leveraging these informative features as inputs, the machine learning model can make more accurate predictions regarding the occurrence of seizures or seizure-free states. Table 6 presents the sensitivity, accuracy, specificity, and F1-score of the MLP classifier using different geometric feature sets. The performance values are reported as mean ± standard deviation.

**Table 6.** Classification performance of the MLP using different geometric feature sets (mean ± standard deviation).

| Feature | Accuracy (%) | Sensitivity (%) | Specificity (%) | F1-Score (%) |
| --- | --- | --- | --- | --- |
| **D1 D2 D3** | 84.34±3.56 | 80.46±2.90 | 88.22±3.16 | 83.29±2.71 |
| **H** | 80.12±4.34 | 78.24±4.29 | 83.09±5.42 | 81.76±4.90 |
| $\hat{A}$ $\hat{B}$ $\hat{C}$ | 85.72±3.11 | 82.17±2.95 | 89.56±3.40 | 85.97±4.52 |
| **D1 D2 D3 H** | 88.89±2.91 | 85.23±2.71 | 91.36±3.13 | 87.73±2.70 |
| **D1 D2 D3 H** $\hat{A}$ $\hat{B}$ $\hat{C}$ | 98.53±2.01 | 95.90±2.76 | 99.24±2.18 | 97.79±1.95 |

## 4. Discussion

The present study investigated geometrical changes in HRV between seizure and seizure-free states using Poincaré, TSM, and QM representations. Among the evaluated geometrical descriptors, the TSM-derived features, particularly the side lengths and height, showed greater separation between the two states, whereas the QM coefficients showed comparatively limited differences. These findings indicate that the geometrical characteristics represented by TSM may provide useful information for distinguishing seizure from seizure-free HRV segments.

The ECG data used in this study were obtained from the Post-Ictal Heart Rate Oscillations in Partial Epilepsy dataset available through PhysioNet. The source cohort consisted of five female patients aged 31–48 years, while the present analysis used seven available ECG recordings containing ten annotated seizure events. Therefore, the seven recordings analyzed in this study should not be interpreted as seven independent patients. ECG-derived HRV was evaluated during the seizure and seizure-free periods defined in the present study, and the resulting geometrical characteristics were compared between these two states.

Changes in cardiac activity associated with epileptic seizures provide a rationale for investigating ECG-derived HRV as a complementary source of information for seizure-related analysis. Previous studies have demonstrated that seizure-associated autonomic changes can be reflected in heart rate and rhythm. Unlike EEG, which directly measures cerebral electrical activity, ECG provides indirect information through cardiovascular responses. Consequently, ECG should not be considered a replacement for EEG; rather, it may provide complementary physiological information that can be obtained using relatively simple and non-invasive monitoring.

The main methodological focus of this study was the geometrical representation of RR-interval dynamics. Conventional Poincaré analysis provides established descriptors of HRV variability, whereas the TSM representation enables additional geometrical characteristics, including side lengths, angles, and height, to be quantified. The results obtained in this study showed greater separation between the seizure and seizure-free states for several TSM-derived features. In contrast, the QM coefficients exhibited smaller differences between the two states, suggesting that the QM representation provided less discriminative information for the present dataset. This difference between the TSM and QM results also indicates that the choice of geometrical representation can influence the information obtained from the same underlying RR-interval dynamics.

Previous studies have investigated seizure classification and detection using a variety of signal-processing and machine-learning approaches. Lu et al. used Sample Entropy and Higuchi’s Fractal Dimension with an SVM classifier and reported an accuracy of 89.8% [38]. Chittala et al. used DWT-based EEG features to distinguish normal, ictal, and inter-ictal segments [39], while Degirmenci and Akan investigated intrinsic time-scale decomposition features with several conventional classifiers [40]. Other studies have employed synchrosqueezing transforms [41], SVM-based approaches [42], conventional HRV features [43], and deep-learning models [44] for seizure-related classification. ECG-based studies have also demonstrated that changes in cardiac activity can provide useful information associated with seizure occurrence [45–47]. Although direct numerical comparison between these studies should be interpreted cautiously because of differences in datasets, signals, feature extraction methods, class definitions, and validation strategies, collectively they support further investigation of ECG-derived features for seizure-related classification.

In the present study, the MLP classifier achieved its highest reported performance using the evaluated geometrical feature set, with a accuracy of 98.53±2.01%, specificity of 99.24±2.18%, sensitivity of 95.90±2.76%, and F1-score of 97.79±1.95%. These results provide preliminary evidence that the extracted geometrical HRV features can discriminate between the seizure and seizure-free segments considered in this dataset. However, the reported performance should be interpreted within the validation design used in this study. The 5-fold cross-validation was performed at the segment level rather than at the subject level; therefore, segments originating from the same subject may contribute to both training and testing across different folds.

Several limitations should be considered when interpreting these findings. First, the source cohort was small, consisting of five patients, and the present analysis included seven ECG recordings containing ten seizure events. Second, the evaluation was based on a single publicly available dataset, without validation on an independent external cohort. Third, segment-level 5-fold cross-validation does not provide a subject-independent assessment and may result in optimistic performance estimates when multiple segments originate from the same individual.

Furthermore, the seizure-free segments used in this study were selected from the period between 10 and 5 min before seizure onset. Therefore, the present results demonstrate discrimination between the specifically defined seizure and seizure-free states and should not by themselves be interpreted as evidence of prospective seizure prediction in unseen patients.

Future studies should evaluate the proposed geometrical representations in larger and more diverse cohorts and use subject-independent validation strategies. External validation on independent ECG datasets would also be important for determining the generalizability of the extracted features. In addition, combining the proposed geometrical descriptors with other HRV features and investigating alternative classification approaches may help determine whether the information captured by TSM provides complementary value for seizure-related ECG analysis.

## 5. Conclusion

This study investigated geometrical representations of ECG-derived HRV for distinguishing between seizure and seizure-free states. The TSM representation provided several geometrical descriptors, including side lengths, angles, and height, with the side-length and height features showing greater separation between the two states. In comparison, the QM coefficients showed more limited differences, suggesting that TSM provided more discriminative geometrical information for the dataset analyzed in this study.

The classification results obtained using the MLP further demonstrated the potential of the extracted geometrical HRV features for distinguishing seizure from seizure-free segments. However, these findings should be considered preliminary because of the small source cohort, the limited number of seizure events, and the use of segment-level 5-fold cross-validation rather than subject-independent validation. Therefore, the present results support the potential of geometrical HRV analysis for seizure-related ECG classification but do not yet establish its effectiveness for prospective seizure prediction in unseen patients.

Future studies should evaluate the proposed geometrical features in larger and independent datasets using subject-independent validation. Further investigation of complementary HRV features and alternative classification approaches may also help determine the generalizability and potential predictive value of the proposed framework.

**Availability of data and materials**

The ECG data analyzed in this study are publicly available in the PhysioNet repository, "Post-Ictal Heart Rate Oscillations in Partial Epilepsy" database (szdb), accessible at https://physionet.org/content/szdb/1.0.0/.

**Declaration of competing interest**

The authors declare that they have no known competing financial interests or personal relationships that could have appeared to influence the work reported in this paper.

**Funding**

This research did not receive any specific grant from funding agencies in the public, commercial, or not-for-profit sectors.

**Author Contributors**

**MKM:** Conceptualization, Methodology, Resources, Supervision, Project administration, Writing – original draft, Writing – review & editing, and approval of the final manuscript. **SAT:** Investigation, Formal analysis, Data curation, and contribution to the development and implementation of the analytical approach. **MK:** Investigation, Data curation, Validation, and contribution to data analysis and interpretation of the results. **NM:** Investigation, Formal analysis, Validation, and contribution to literature investigation and interpretation of the findings.

**Ethical approval**

This study used a publicly available, de-identified dataset (PhysioNet szdb database). No new data collection involving human participants was performed by the authors. The original data collection was conducted under a protocol approved by the Committee on Clinical Investigations of Beth Israel Deaconess Medical Center, as reported in the original data-generating study.

# Acknowledgments

Not applicable.